\documentclass[aps,preprint,onecolumn,floatfix,superscriptaddress,nofootinbib,pra]{revtex4-1}
\usepackage{amsmath}
\usepackage{graphicx,bm}
\usepackage[colorlinks,citecolor=blue]{hyperref}
\usepackage{slashed}
\usepackage[normalem]{ulem}
\usepackage{booktabs}
\usepackage{graphicx,array,tabularx}

\begin{document}

\title{Multimode Migdal Effect for Light Dark Matter in Polyatomic Targets}
\author{Tianshun Song}
\affiliation{School of Physical Science and Technology, Xinjiang University, Urumqi 830046, China}

\author{Murat Abdughani}
\email{mulati@xju.edu.cn}
\affiliation{School of Physical Science and Technology, Xinjiang University, Urumqi 830046, China}

\author{Arapat Ablimit}
\email{aablimit@xju.edu.cn}
\affiliation{School of Physical Science and Technology, Xinjiang University, Urumqi 830046, China}

\begin{abstract}
Extending the molecular Migdal effect to polyatomic targets requires a unified treatment of electronic excitation, multimode vibrational recoil, and coherent nuclear interference. Guided by exploratory electronic-structure calculations on candidate molecules including CH$_4$, H$_2$O, HCl, and NO, we select NH$_3$ and HCN as representative nonlinear and linear polyatomic systems, respectively. We compute state-resolved dark-matter--nucleon cross-section projections for both molecules under heavy- and light-mediator interactions using a common exposure normalization, benchmarked against diatomic CO. Our NH$_3$ model separates strongly mode-selective nonadiabatic electronic coupling from a fully multimode nuclear recoil response. In HCN, destructive interference between the C--H and C--N bond contributions suppresses the nonadiabatic coupling rate relative to the incoherent bond sum by approximately 65\% for a heavy mediator and 50\% for a light mediator at the sampled dark-matter masses of 99 and 200~MeV. Switching to a light mediator shifts the response toward smaller momentum transfers, moving peak sensitivity to lower masses and suppressing truncation dependence. These results connect electronic structure, coherent multimode recoil, and mediator kinematics for sub-GeV dark-matter searches.
\end{abstract}
\maketitle

\section{Introduction}\label{sec:intro}
Astrophysical and cosmological observations provide compelling evidence that
dark matter constitutes roughly $85\%$ of the matter density of the Universe,
yet its particle nature and non-gravitational interactions remain unknown
\cite{Bertone2005,Planck2018}. For decades, direct-detection experiments have
focused primarily on weakly interacting massive particles (WIMPs) with
masses in the GeV--TeV range, setting stringent limits on elastic nuclear
recoils without a confirmed signal \cite{Billard2022}. This null result,
together with well-motivated hidden-sector models, has driven growing
theoretical and experimental interest in sub-GeV (light) dark matter
\cite{Knapen2017,Essig2012,Kahn2022}. In this mass regime, however, elastic
nuclear scattering transfers recoil energies far below the keV-scale
thresholds of conventional detectors because the dark-matter kinetic energy
is small ($E_\chi \sim m_\chi v^2 / 2$, with $v \sim 10^{-3}c$) and the
kinematic matching to heavy target nuclei is poor.

Low-threshold experiments have extended nuclear-recoil searches to
lighter dark matter, as demonstrated by CRESST-III~\cite{CRESST2019}.
A complementary approach exploits electronic excitations accompanying
nuclear recoils~\cite{Essig2012,Kahn2022}. In the Migdal effect, a sudden perturbation to nuclear motion induces an
electronic transition because electronic and nuclear degrees of freedom are
coupled \cite{Migdal1941,Ibe2018,Dolan2018}. In isolated atoms, theoretical studies
have refined atomic transition probabilities and clarified the connection
between Migdal ionization and direct dark-matter--electron scattering while
preserving their distinct interaction structures and kinematics
\cite{Essig2020,Baxter2020,Cox2023}, providing a basis for interpreting
ionization signals in direct-detection experiments. Searches using
xenon, germanium, argon, and silicon have placed bounds on sub-GeV
dark-matter--nucleon interactions through the Migdal effect
\cite{XENON2019,CDEX2019,DarkSide2023,PandaX2023,SENSEI2025}.
Subsequent semiconductor treatments have further demonstrated how electronic
band structure and collective lattice excitations reshape the scattering
response \cite{Knapen2021,Berghaus2023,Liang2022}. Together, these studies underscore
that Migdal rates are strongly target dependent and motivate dedicated
calculations for molecular systems.

Molecular targets offer distinct physical advantages for light dark-matter
searches, including lower electronic excitation energies
($\sim 6\text{--}10~\mathrm{eV}$) than typical noble-gas ionization
thresholds, light constituent nuclei such as hydrogen that improve kinematic
matching to MeV-scale dark matter, and internal vibrational degrees of
freedom with orientation-dependent scattering matrix elements
\cite{Essig2019,Blanco2020}. The molecular Migdal effect has been formulated
for diatomic benchmarks \cite{Blanco2022}, and laboratory measurements of the
neutron-induced Migdal effect---pursued by dedicated experimental programs
\cite{Araujo2023} and recently demonstrated directly \cite{Yi2026}---have
also been proposed to test molecular Migdal excitations in diatomic gases
\cite{Kahn2024}. Extending this framework from diatomic to polyatomic molecules,
however, introduces qualitatively new multimode physics. Whereas a diatomic
molecule possesses a single vibrational coordinate, a polyatomic molecule
with $N$ atoms supports $f = 3N - 6$ (nonlinear) or $f = 3N - 5$ (linear)
internal modes. This multidimensional nuclear space gives rise to electronic
mode selectivity alongside multimode recoil overlaps, interplay between
stretching and bending coordinates, and coherent interference among distinct
atomic displacements.

In the molecular Migdal formalism, electronic transitions proceed through
center-of-mass recoil (CMR) and nonadiabatic coupling (NAC) contributions
\cite{Blanco2022}. The NAC matrix element is governed by derivatives of the
electronic wavefunctions with respect to nuclear coordinates
\cite{Baer2002,Yarkony2012}, while the nuclear recoil overlaps determine which
vibrational final states are populated. For each final state, scattering
amplitudes associated with individual nuclei must be summed coherently
before squaring, preserving both relative electronic signs and nuclear
recoil phases. Evaluating this response in a state-resolved
manner---assigning each vibrational configuration its own coherent
amplitude, excitation energy, and galactic-halo weight---cleanly separates
electronic mode selectivity from nuclear final-state completeness. It also
provides a controlled setting to compare heavy-mediator (contact) and
light-mediator ($q^{-2}$) dark-matter interactions \cite{Essig2012}, which
arise naturally in dark-sector models and weight the molecular recoil form
factor toward very different momentum-transfer regimes.

To identify suitable targets for investigating the polyatomic Migdal
effect, we first performed exploratory electronic-structure calculations
across a set of diatomic and polyatomic molecules, including HCl, NO,
CH$_4$, H$_2$O, NH$_3$, and HCN. These candidates span distinct
equilibrium geometries, electronic configurations, and vibrational degrees
of freedom. For selected electronic transitions, these exploratory
calculations evaluated excitation energies, transition dipole moments, and
nonadiabatic derivative couplings. In particular, we examined the
derivative couplings along the bond-stretching coordinates of HCl and NO,
as well as along the symmetric stretching, asymmetric stretching, and
bending coordinates of H$_2$O. This preliminary survey motivated a
systematic study of how molecular geometry and the directional structure
of electronic couplings govern the multimode recoil response.

Guided by these findings, in this work we select NH$_3$ and HCN for
detailed state-resolved calculations because their complementary molecular
geometries isolate distinct aspects of the polyatomic Migdal effect.
Ammonia (NH$_3$), a nonlinear pyramidal molecule with six vibrational
modes and a near-degenerate electronic $E$-state pair, provides a
representative system for investigating how strongly mode-selective
electronic derivative coupling coexists with a multimode nuclear recoil
response. Linear hydrogen cyanide (HCN), with two chemically distinct
bonds, enables us to resolve the relative signs of the C--H and C--N
bond-coordinate derivatives, quantify their interference in the coherent
recoil amplitude, and assess the contribution of transverse bending
excitations. Using a reconstructed diatomic CO Morse model as a benchmark
\cite{Blanco2022}, we evaluate the CMR and NAC contributions within a
common scattering-rate framework. We further compare heavy- and
light-mediator interactions under a common exposure normalization to
determine how momentum-transfer weighting shapes the projected
cross-section sensitivities and their dependence on vibrational occupation
truncation.

The remainder of this paper is organized as follows. Section~\ref{sec:theoretical} summarizes
the state-resolved theoretical framework, coherent atomic recoil amplitudes,
and mediator-dependent rate expressions. Section~\ref{sec:electronic-structure} presents the
electronic-structure inputs for NH$_3$ and HCN together with local
derivative-coupling consistency checks. Section~\ref{sec:coherent-recoil-and-occupation-dependence} analyzes coherent
interference and vibrational occupation-cutoff dependence. Section~\ref{sec:mediator} reports
the heavy- and light-mediator cross-section projections---including the CO
benchmark---and resolves the mediator shift in momentum space. Section~\ref{sec:numerical-scope}
discusses the physical interpretation and scope of the model, including
sensitivity to bending coordinates, and Section~\ref{sec:conclusions} summarizes our
conclusions. Appendix~\ref{sec:updated-four-mode-hcn-comparison} quantifies the four-mode bending-coordinate
extension for HCN, and Appendix~\ref{sec:reproducible-numerical-record} documents the numerical grid and basis
specifications and the NH$_3$ excitation-gap test.

\section{Theoretical framework}\label{sec:theoretical}

\subsection{Electronic and vibrational final
states}\label{electronic-and-vibrational-final-states}

In the Born--Oppenheimer representation, the molecular wavefunction is
written approximately as
\begin{equation}
\Psi_{\alpha,\mathbf{v}}(\mathbf{r},\mathbf{R}) \simeq \psi_{\alpha}(\mathbf{r};\mathbf{R})\chi_{\alpha,\mathbf{v}}(\mathbf{R}),
\label{eq:1}
\end{equation}
where \(\alpha\) labels the electronic potential-energy surface and
\(\mathbf{v} = (v_{1},\ldots,v_{f})\) denotes the vibrational occupation
vector. A nonlinear molecule with \(N\) atoms possesses \(f = 3N - 6\)
internal vibrational modes, whereas a linear molecule has \(f = 3N - 5\).
Within the common-harmonic-surface approximation adopted in our numerical
model, the internal excitation energy is
\begin{equation}
\Delta E_{\alpha,\mathbf{v}} = \Delta E_{\alpha}^{e} + \sum_{k = 1}^{f} v_{k}\hbar\omega_{k},
\label{eq:2}
\end{equation}
which assumes identical normal coordinates and harmonic frequencies \(\omega_{k}\) on the ground (\(\alpha = 0\)) and excited electronic surfaces, with vibrational energies measured relative to their common zero-point energy. Excited-state equilibrium displacements, Duschinsky mode mixing, and anharmonic corrections lie outside this approximation.

Following the molecular-rate formulation of Ref.~\cite{Blanco2022}, our principal
calculations adopt the reference minimum dark-matter speed
\begin{equation}
v_{\min}^{\mathrm{ref}}(q) = \frac{\Delta E_{\alpha,\mathbf{v}}}{q} + \frac{q}{2m_{\chi}},
\label{eq:3}
\end{equation}
which holds in the limit \(m_{\chi} \ll M_{T}\), where \(M_{T}\) is the
total molecular mass. For a freely translating isolated molecule, replacing
\(m_{\chi}\) in the second term by the dark-matter--molecule reduced mass
\(\mu_{\chi T} = m_{\chi} M_{T}/(m_{\chi} + M_{T})\) includes the
center-of-mass translational recoil energy; we verify the impact of this
prescription separately using matched mediator inputs (Sec.~\ref{sec:numerical-scope}). Each
vibrational final state enters with its own excitation energy and halo
weight. Because rotational level spacings (\(\sim 10^{-4}\text{--}10^{-3}~\mathrm{eV}\)) are negligible compared with the electronic excitation gaps considered here (\(\sim 6\text{--}10~\mathrm{eV}\)), we do not resolve rotational transitions; summing over unresolved rotational final states by closure reduces to an isotropic average over molecular orientations.

The galactic dark-matter halo is modeled by a truncated, boosted Maxwellian
velocity distribution \(f(\mathbf{v})\) characterized by dispersion
\(v_{0} = 220~\mathrm{km~s^{-1}}\), escape speed
\(v_{\mathrm{esc}} = 544~\mathrm{km~s^{-1}}\), Earth speed
\(v_{E} = 234~\mathrm{km~s^{-1}}\), and local density
\(\rho_{\chi} = 0.4~\mathrm{GeV~cm^{-3}}\), matching Ref.~\cite{Blanco2022}
(see Ref.~\cite{Baxter2021} for standard direct-detection reporting
conventions). The kinematic condition
\(v_{\min}^{\mathrm{ref}}(q) \leq v_{\max} \equiv v_{\mathrm{esc}} + v_{E}\)
restricts the momentum transfer to \(q_{-} \leq q \leq q_{+}\), where
\begin{equation}
q_{\pm} = m_{\chi} v_{\max}\left(1 \pm \sqrt{1 - \frac{2\Delta E_{\alpha,\mathbf{v}}}{m_{\chi} v_{\max}^{2}}}\right),
\label{eq:qbounds}
\end{equation}
requiring \(m_{\chi} v_{\max}^{2} \geq 2\Delta E_{\alpha,\mathbf{v}}\) for a
channel to be kinematically open. The halo velocity integral enters the
scattering rate through the mean inverse speed
\begin{equation}
\eta(v_{\min}) = \int_{v > v_{\min}} d^{3}v\,\frac{f(\mathbf{v})}{v}.
\label{eq:eta}
\end{equation}
In numerical evaluations, the harmonic vibrational basis is truncated by a
total occupation cutoff,
\begin{equation}
\sum_{k = 1}^{f} v_{k} \leq N_{\max}, \qquad N_{\mathrm{states}} = \binom{N_{\max} + f}{f}.
\label{eq:4}
\end{equation}
The sensitivity of the projected cross sections to \(N_{\max}\) is
quantified in Sec.~\ref{sec:coherent-recoil-and-occupation-dependence}; regimes approaching molecular binding or dissociation
thresholds require an explicit anharmonic or dissociative potential beyond
this harmonic basis.

\subsection{Coherent atomic recoil}\label{coherent-atomic-recoil}

Let \(\mathbf{R}_{A} = \mathbf{R}_{A}^{0} + \sum_{k=1}^{f}\mathbf{L}_{Ak}Q_{k}\)
denote the position of nucleus \(A\) relative to the molecular center of
mass, where \(\mathbf{R}_{A}^{0}\) is its equilibrium coordinate, \(Q_{k}\)
is the \(k\)th normal coordinate, and the mass-normalized displacement
vectors satisfy \(\sum_{A} M_{A} |\mathbf{L}_{Ak}|^{2} = 1\) in
electron-mass atomic units. With the overall center-of-mass translation
factored out, the internal nuclear recoil overlap is
\begin{equation}
F_{A,\mathbf{v}}(\mathbf{q}) = \langle\chi_{\alpha,\mathbf{v}}| \exp(i\mathbf{q} \cdot \mathbf{R}_{A}) |\chi_{0,\mathbf{0}}\rangle.
\label{eq:5}
\end{equation}
In the common harmonic model (working in atomic units with
\(\hbar = m_{e} = 1\)), this overlap factorizes across normal modes as
\begin{equation}
F_{A,\mathbf{v}}(\mathbf{q}) \simeq e^{i\mathbf{q} \cdot \mathbf{R}_{A}^{0}} \prod_{k = 1}^{f}\left[ e^{-\lambda_{Ak}^{2}/2}\frac{(i\lambda_{Ak})^{v_{k}}}{\sqrt{v_{k}!}} \right], \qquad \lambda_{Ak} = \frac{\mathbf{q} \cdot \mathbf{L}_{Ak}}{\sqrt{2\omega_{k}}}.
\label{eq:6}
\end{equation}

The electronic derivative coupling with respect to nucleus \(A\) is defined
as \(\mathbf{d}_{\alpha 0}^{A} = \langle\psi_{\alpha}|\nabla_{\mathbf{R}_{A}}\psi_{0}\rangle\) \cite{Blanco2022,Baer2002}. Evaluating \(\mathbf{d}_{\alpha 0}^{A}\) at the
equilibrium geometry \(\mathbf{R}^{0}\) (so that it factors out of the
vibrational overlap) and working to leading order in nonadiabatic
perturbation theory (\(\sum_{k} v_{k}\hbar\omega_{k} \ll \Delta E_{\alpha}^{e}\)),
the nonadiabatic coupling (NAC) amplitude is, up to an overall phase,
\begin{equation}
\mathcal{M}_{\alpha,\mathbf{v}}^{\mathrm{NAC}}(\mathbf{q}) = \frac{1}{\Delta E_{\alpha}^{e}}\sum_{A}\frac{a_{A}}{M_{A}}(\mathbf{q} \cdot \mathbf{d}_{\alpha 0}^{A})F_{A,\mathbf{v}}(\mathbf{q}).
\label{eq:7}
\end{equation}
In the dipole limit \((m_{e}/M_{T})\,q a_{0} \ll 1\), the corresponding
center-of-mass recoil (CMR) amplitude in atomic units is
\begin{equation}
\mathcal{M}_{\alpha,\mathbf{v}}^{\mathrm{CMR}}(\mathbf{q}) = i\,\frac{\mathbf{q} \cdot \mathbf{D}_{\alpha 0}}{M_{T}}\sum_{A} a_{A} F_{A,\mathbf{v}}(\mathbf{q}),
\label{eq:cmr}
\end{equation}
where \(\mathbf{D}_{\alpha 0} = \langle\psi_{\alpha}|\sum_{j}\mathbf{r}_{j}|\psi_{0}\rangle\)
is the electronic transition dipole moment and \(M_{T} = \sum_{A} M_{A}\) is
the total molecular mass in electron-mass units.

Throughout this work, we assume spin-independent isoscalar couplings with
\(a_{A} = A_{A}\), where \(A_{A}\) is the nuclear mass number (the nuclear
form factor satisfies \(F_{N}(q) \simeq 1\) over the sub-MeV momentum
transfers relevant here). Note the distinct nuclear-mass scaling of the two
mechanisms: in Eq.~\eqref{eq:7}, the ratio \(a_{A}/M_{A} \approx 1/m_{N}\)
weights light (H) and heavier (C, N) nuclei almost equally, whereas in
Eq.~\eqref{eq:cmr} heavier nuclei carry larger relative weights
\(A_{A}/M_{T}\). Crucially, in both amplitudes the coherent sum over nuclei
\(A\) is performed before squaring, preserving relative electronic coupling
signs and nuclear recoil phases. After converting nuclear masses and momenta
to atomic units, \(\mathcal{M}_{\alpha,\mathbf{v}}^{\mathrm{NAC}}\) and
\(\mathcal{M}_{\alpha,\mathbf{v}}^{\mathrm{CMR}}\) are dimensionless and
enter the rate integral directly. CMR and NAC interfere only when they
populate the same final electronic and vibrational state; the channels
selected below are evaluated separately.

\subsection{Mediator dependence}\label{mediator-dependence}

To parameterize the momentum dependence of the dark-matter--nucleon
interaction, we consider standard heavy-mediator (\(m_{\phi} \gg q\)) and
light-mediator (\(m_{\phi} \ll q\)) form factors \cite{Essig2012},
\begin{equation}
F_{\mathrm{DM}}^{\mathrm{H}}(q) = 1, \qquad F_{\mathrm{DM}}^{\mathrm{L}}(q) = \left(\frac{q_{\mathrm{ref}}}{q}\right)^{2}, \qquad q_{\mathrm{ref}} = \alpha m_{e} \simeq 3.729~\mathrm{keV}.
\label{eq:8}
\end{equation}
The reference dark-matter--nucleon cross section \(\bar{\sigma}_{n}\) is
defined at the fixed reference momentum \(q_{\mathrm{ref}}\), independent of
\(m_{\chi}\), so the light-mediator rate carries a weighting factor
\((q_{\mathrm{ref}}/q)^{4}\). Within each molecular channel, heavy- and
light-mediator calculations share identical electronic inputs, coherent
atomic amplitudes, vibrational bases, kinematics, and orientation
quadratures.

For isotropically oriented molecules, the expected number of signal events
is
\begin{equation}
\begin{aligned}
N_{\mathrm{sig}} &= \mathcal{E}\epsilon N_{T}\frac{\rho_{\chi}}{m_{\chi}}\frac{\bar{\sigma}_{n} c}{\mu_{\chi n}^{2}} R_{F}, \\
R_{F} &= \sum_{\mathbf{v}} \int_{q_{-}}^{q_{+}} dq\,\frac{q}{2}\eta(v_{\min})\langle|\mathcal{M}_{\alpha,\mathbf{v}}|^{2}\rangle_{\Omega}|F_{\mathrm{DM}}(q)|^{2},
\end{aligned}
\label{eq:9}
\end{equation}
where \(\langle|\mathcal{M}_{\alpha,\mathbf{v}}|^{2}\rangle_{\Omega} \equiv (4\pi)^{-1}\int d\Omega_{\hat{\mathbf{q}}}\,|\mathcal{M}_{\alpha,\mathbf{v}}(\mathbf{q})|^{2}\)
is the isotropic average over recoil directions in the molecular frame, \(N_{T} = 1000 N_{A}/M_{\mathrm{molar}}\) is the number of
molecules per kilogram (for molar mass \(M_{\mathrm{molar}}\) in
\(\mathrm{g~mol^{-1}}\)), \(\mu_{\chi n}\) is the dark-matter--nucleon
reduced mass, and \(\eta(v_{\min})\) is evaluated in units with \(c = 1\).
Momenta and masses inside the rate integral are expressed in \(\mathrm{eV}\),
the molecular amplitudes are dimensionless in atomic units, the explicit
factor of \(c\) converts the dark-matter flux to \(\mathrm{cm~s^{-1}}\), and
the exposure \(\mathcal{E}\) includes the conversion from years to seconds.

We obtain idealized sensitivity projections by imposing
\(N_{\mathrm{sig}} = 3\) in Eq.~\eqref{eq:9} (corresponding to a \(95\%\)
C.L. zero-background benchmark under Poisson statistics) for a reference
exposure \(\mathcal{E} = 1~\mathrm{kg~yr}\) and unit detection efficiency
\(\epsilon = 1\). At fixed molecular inputs, the ratio of light- to
heavy-mediator projected cross sections obeys
\(\bar{\sigma}_{n}^{\mathrm{L}}/\bar{\sigma}_{n}^{\mathrm{H}} = R_{\mathrm{H}}/R_{\mathrm{L}}\),
providing a direct internal cross-check on the rate normalization.

\section{Electronic structure and numerical
inputs}\label{sec:electronic-structure}

\subsection{\texorpdfstring{NH$_3$ benchmark}{NH3 benchmark}}\label{nh_3-benchmark}

\begin{figure}[!htbp]
\centering
\includegraphics[width=\linewidth]{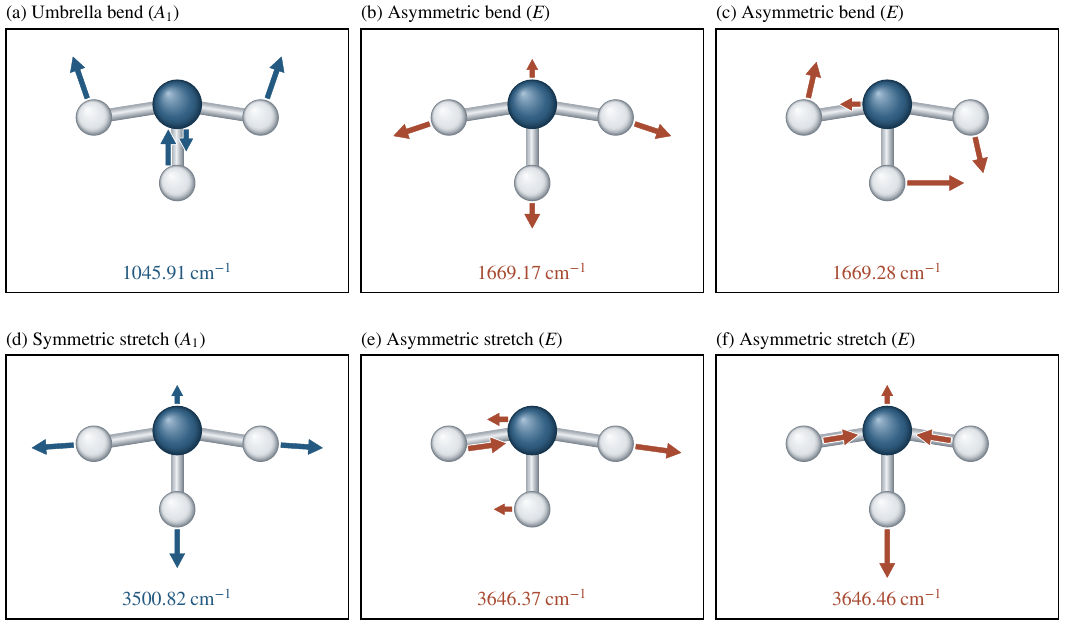}
\caption{Normal modes of NH$_3$ and their calculated harmonic wavenumbers.
Panels (a) and (d) show the $A_1$ umbrella bend and symmetric stretch,
respectively. Panels (b) and (c) show the two components of the $E$
asymmetric bend, and panels (e) and (f) show those of the $E$ asymmetric
stretch. Arrows indicate projected atomic displacement directions.
Their lengths are adjusted for visibility.}
\label{fig:nh3-modes}
\end{figure}

We optimized the ground-state geometry of NH$_3$ at the
CCSD(T)-F12b/VTZ-F12 level using Molpro~2025.4
\cite{Werner2012,Werner2020}. At this geometry, we computed a numerical
MP2/aug-cc-pVTZ Hessian to obtain the six normal modes and their harmonic
wavenumbers (Fig.~\ref{fig:nh3-modes}). The two $A_1$ modes are the
umbrella bend at $1045.91~\mathrm{cm}^{-1}$ and the symmetric stretch at
$3500.82~\mathrm{cm}^{-1}$. The remaining four modes form two
near-degenerate $E$ pairs: asymmetric bends at $1669.17$ and
$1669.28~\mathrm{cm}^{-1}$ and asymmetric stretches at $3646.37$ and
$3646.46~\mathrm{cm}^{-1}$.

We computed the Cartesian nonadiabatic derivative couplings analytically
at the SA-CASSCF(8e,10o)/aug-cc-pVTZ level, averaging over four $A'$
and three $A''$ singlet roots in $C_s$ symmetry. For the reference NAC
calculation, we use the vertical excitation energy of $6.7428~\mathrm{eV}$
for the $1.1\to 3.1$ transition and the corresponding derivative coupling
computed at the same level of theory. The $3.1$ ($A'$) and $1.2$ ($A''$)
roots are separated by $3.15~\mathrm{meV}$ and have mutually orthogonal,
predominantly transverse transition dipoles. We treat these roots as a
near-degenerate electronic $E$ pair and approximate the total rate for
the pair by twice the orientationally averaged rate for the $3.1$ component.

Before constructing the coherent atomic amplitude, we project the
Cartesian derivative coupling vector onto the internal vibrational
subspace to remove translational and rotational components. In accordance
with the $C_{3v}$ selection rules for an $A_1\to E$ electronic transition,
the four $E$ modes in Fig.~\ref{fig:nh3-modes}(b), (c), (e), and (f)
account for approximately $99.97\%$ of the sum of squared projections
of the derivative coupling onto the six normal modes. The residual
$0.03\%$ in the two $A_1$ modes reflects slight numerical symmetry
breaking. Both $A_1$ modes nevertheless contribute to the nuclear recoil
overlaps $F_{A,\mathbf{v}}(\mathbf{q})$. We therefore retain all six modes
in the sum over vibrational final states. The reference cutoff
$N_{\max}=10$ includes $8008$ configurations. In Sec.~\ref{sec:coherent-recoil-and-occupation-dependence}, we assess
the cutoff dependence by increasing $N_{\max}$ to $12$
($18\,564$ configurations).

For the NH$_3$ CMR channel, we consider the dipole-allowed transition
from the ground state to the $3s\,^1A_1$ excited state. We adopt the
EOM-CCSD/aug-cc-pV6Z(g)+R vertical excitation energy
$\Delta E=6.672~\mathrm{eV}$ and length-gauge oscillator strength
$f_L=0.0824$ reported by Lim\~ao-Vieira \textit{et al.}
\cite{LimaoVieira2019}. With $\Delta E$ expressed in atomic units,
the relation $f_L=\frac{2}{3}\Delta E|\mathbf{D}|^2$ gives a transition
dipole magnitude of $|\mathbf{D}_{\alpha 0}|=0.710~e a_0$. The transition
dipole lies along the molecular $C_3$ axis. The CMR and NAC projections
thus correspond to distinct electronic final states, $3s\,^1A_1$ and
$E$, respectively, evaluated on the same six-mode nuclear recoil basis.

\subsection{HCN reference geometry and electronic
states}\label{hcn-reference-geometry-and-electronic-states}

The HCN reference geometry is linear along the $z$ axis, with C at
$(0,0,0)$, H at $(0,0,-2.0100)$, and N at $(0,0,2.1840)~\mathrm{bohr}$
($r_{\mathrm{CH}} = 2.0100~\mathrm{bohr}$,
$r_{\mathrm{CN}} = 2.1840~\mathrm{bohr}$). Electronic wavefunctions were
computed in Molpro \cite{Werner2012,Werner2020} using the aug-cc-pVDZ basis
\cite{Dunning1989,Kendall1992} and three-root state-averaged CASSCF with ten active
electrons in eight active orbitals \cite{Roos1980,Werner1985,Knowles1985,Werner1981,MolproMulti},
working in $C_{2v}$ as the largest Abelian subgroup of $C_{\infty v}$.
Within the singlet $A_1$ symmetry block (denoted by suffix $.1$), roots
$1.1$, $2.1$, and $3.1$ have reference energies of $-92.9688$, $-92.6194$,
and $-92.5939~\mathrm{hartree}$, corresponding to vertical excitation
energies of $9.5068~\mathrm{eV}$ ($1.1 \to 2.1$) and $10.2024~\mathrm{eV}$
($1.1 \to 3.1$).

Although root $2.1$ lies lower in energy, central-difference DDR tests
($h = 0.005~\mathrm{bohr}$) show that its axial derivative couplings are
numerically negligible at the linear reference geometry
($\sim 10^{-8}~\mathrm{bohr^{-1}}$ along C--H and vanishing to reported
precision along C--N). By contrast, root $3.1$ exhibits substantial
couplings along both stretching coordinates ($0.0938$ and
$0.0649~\mathrm{bohr^{-1}}$, respectively) and is therefore selected for
the HCN NAC channel, using its $10.2024~\mathrm{eV}$ excitation gap
directly in the rate integral. We label these states by their singlet $A_1$
symmetry in $C_{2v}$; a definitive $C_{\infty v}$ spectroscopic assignment
and treatment of excited-state bending distortions require state tracking
beyond the linear reference geometry.

Harmonic vibrational frequencies and normal-mode displacement vectors were
obtained from an analytic ground-state CASSCF(10e,8o)/aug-cc-pVDZ Hessian
\cite{MolproFreq} at the same linear reference geometry, yielding a degenerate
bending pair at $741.16~\mathrm{cm^{-1}}$ and two axial stretches at
$2215.36~\mathrm{cm^{-1}}$ (predominantly C--N) and
$3601.22~\mathrm{cm^{-1}}$ (predominantly C--H). Because the first-order
electronic derivative coupling for an $A_1 \to A_1$ transition at linear
geometry lies purely along the molecular axis and has zero projection onto
transverse bending coordinates, the primary HCN projections retain the two
stretching modes. Appendix~\ref{sec:updated-four-mode-hcn-comparison} quantifies
the four-mode extension obtained by adding reconstructed transverse bending
vectors at $741.16~\mathrm{cm^{-1}}$ while preserving the reference
geometry and stretching vectors.

\subsection{Derivative couplings and local
consistency}\label{derivative-couplings-and-local-consistency}

\begin{figure}[!htbp]
\centering
\includegraphics[width=0.9\linewidth,height=0.68\textheight,keepaspectratio]{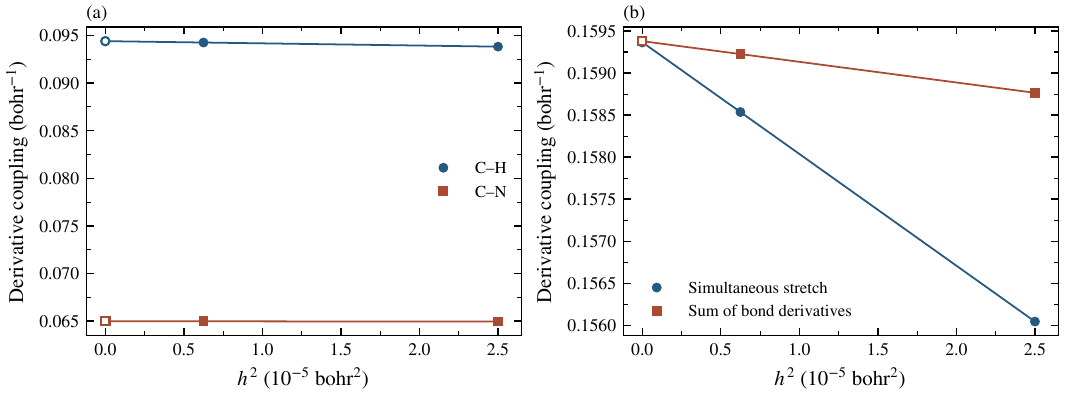}%
\caption{Local consistency of the HCN derivative couplings. (a) C--H and
C--N couplings at two finite-difference steps. (b) Direct
simultaneous-stretch coupling compared with the sum of the two bond
derivatives. Filled symbols denote finite-step calculations; open symbols
at $h = 0$ denote Richardson extrapolations, with lines indicating the
assumed leading $h^2$ scaling.}
\label{fig:2}
\end{figure}

Defining the bond-stretch coordinates $r_{\mathrm{CH}} = z_{\mathrm{C}} - z_{\mathrm{H}}$
and $r_{\mathrm{CN}} = z_{\mathrm{N}} - z_{\mathrm{C}}$, we evaluate the
two individual bond derivatives ($g_{\mathrm{CH}}$, $g_{\mathrm{CN}}$) and
an independent simultaneous-stretch derivative ($g_{\mathrm{mix}}$) from a
common electronic reference using central finite differences in the Molpro
DDR procedure, which combines reference and displaced wavefunctions via
transition density matrices \cite{MolproNACME}. For a collective displacement $s$
satisfying $dr_{\mathrm{CH}}/ds = dr_{\mathrm{CN}}/ds = 1$, linearity of
the directional derivative requires
\begin{equation}
g_{\mathrm{mix}} = g_{\mathrm{CH}} + g_{\mathrm{CN}}.
\label{eq:10}
\end{equation}
Table~\ref{tab:1} lists the finite-difference results at
$h = 0.0050$ and $0.0025~\mathrm{bohr}$. Assuming a leading $O(h^2)$
discretization error, two-step Richardson extrapolation yields
$g(0) = [4g(h/2) - g(h)]/3$, as illustrated in Fig.~\ref{fig:2}.

\begin{table}[!htbp]
\centering
\caption{HCN derivative couplings (in $\mathrm{bohr^{-1}}$) for the
$1.1 \to 3.1$ transition from central finite differences. The final row
gives the two-step Richardson extrapolation under a leading $h^2$ error
model.}
\label{tab:1}
\begin{tabular}{lrrr}
\hline
Step $h$ (bohr) & $g_{\mathrm{CH}}$ & $g_{\mathrm{CN}}$ & $g_{\mathrm{mix}}$ \\
\hline
0.0050       & 0.093818 & 0.064946 & 0.156044 \\
0.0025       & 0.094252 & 0.064974 & 0.158536 \\
Extrapolated & 0.094396 & 0.064983 & 0.159367 \\
\hline
\end{tabular}
\end{table}

The extrapolated bond sum ($0.159379~\mathrm{bohr^{-1}}$) agrees with the derivative for
simultaneous stretching of both bonds
($0.159367~\mathrm{bohr^{-1}}$) to approximately $0.008\%$. This local
directional-derivative check confirms the relative signs of the C--H and
C--N couplings entering the coherent recoil amplitude; assessing systematic
electronic-structure uncertainties beyond the finite-difference step error
would require larger basis sets and active-space variations.

For atoms ordered as (C, H, N), the resulting axial Cartesian derivative
vector is
\begin{equation}
\mathbf{d}_{z} = (g_{\mathrm{CH}} - g_{\mathrm{CN}},\, -g_{\mathrm{CH}},\, g_{\mathrm{CN}})
\simeq (0.029413,\, -0.094396,\, 0.064983)~\mathrm{bohr^{-1}},
\label{eq:11}
\end{equation}
which identically satisfies the translational sum rule
$\sum_{A} d_{z,A} = 0$. Note that the hydrogen and nitrogen components carry
opposite signs, a feature that directly drives destructive interference in
the coherent atomic recoil amplitude (Sec.~\ref{sec:coherent-recoil-and-occupation-dependence}). Projecting $\mathbf{d}_{z}$
onto the $k$th mass-normalized stretching mode yields
\begin{equation}
G_{k} = g_{\mathrm{CH}}(L_{\mathrm{C}z,k} - L_{\mathrm{H}z,k}) + g_{\mathrm{CN}}(L_{\mathrm{N}z,k} - L_{\mathrm{C}z,k}),
\label{eq:12}
\end{equation}
where the displacement vectors satisfy
$\sum_{A} M_{A}\,\mathbf{L}_{Ak}\cdot\mathbf{L}_{Al} = \delta_{kl}$ with
atomic masses $M_A$ in $\mathrm{amu}$ (so that $\mathbf{L}_{Ak}$ carries
units of $\mathrm{amu}^{-1/2}$). In this standard quantum-chemistry
convention, the two stretching modes give
$G_{3} = +0.03878~\mathrm{bohr^{-1}\,amu^{-1/2}}$ and
$G_{4} = -0.08781~\mathrm{bohr^{-1}\,amu^{-1/2}}$, where the overall signs
follow the phase convention of the normal-mode vectors. Before evaluating
the recoil overlaps in Eq.~\eqref{eq:6}, all displacement vectors are
converted to electron-mass atomic units.

\section{Coherent recoil and occupation
dependence}\label{sec:coherent-recoil-and-occupation-dependence}

The NH$_3$ benchmark highlights the distinction between electronic mode
selectivity and nuclear final-state support. Although the two $E$-symmetry
mode pairs near $1669$ and $3646~\mathrm{cm^{-1}}$ carry approximately
$99.97\%$ of the squared projected nonadiabatic coupling, the remaining
$A_1$ modes still possess nonzero nuclear displacement vectors
$\mathbf{L}_{Ak}$ and therefore nonzero recoil parameters $\lambda_{Ak}$ in
Eq.~\eqref{eq:6}. Exciting these electronically uncoupled modes
redistributes recoil probability into higher-energy final states
$\Delta E_{\alpha,\mathbf{v}}$, modifying $v_{\min}$ and the galactic-halo
weight $\eta(v_{\min})$. All six vibrational modes must therefore be
retained in the nuclear recoil basis.

For linear HCN, substituting the axial derivative vector of
Eq.~\eqref{eq:11} into Eq.~\eqref{eq:7} separates the coherent NAC
amplitude for a given vibrational final state into two individually
translation-invariant bond contributions,
\begin{equation}
\mathcal{M}_{\mathrm{CH}} = g_{\mathrm{CH}}(W_{\mathrm{C}} - W_{\mathrm{H}}), \qquad
\mathcal{M}_{\mathrm{CN}} = g_{\mathrm{CN}}(W_{\mathrm{N}} - W_{\mathrm{C}}),
\label{eq:m_bond}
\end{equation}
where $W_{A} \equiv (a_{A} q_{z} / M_{A}\Delta E_{\alpha}^{e})\,F_{A,\mathbf{v}}(\mathbf{q})$
collects the nuclear recoil overlap and atomic kinematic prefactor for
nucleus $A$. Because both bond terms populate the same final state, the
squared amplitude retains their cross term,
\begin{equation}
|\mathcal{M}_{\mathrm{tot}}|^{2} = |\mathcal{M}_{\mathrm{CH}}|^{2} + |\mathcal{M}_{\mathrm{CN}}|^{2} + 2\operatorname{Re}\!\left(\mathcal{M}_{\mathrm{CH}}\mathcal{M}_{\mathrm{CN}}^{*}\right).
\label{eq:13}
\end{equation}
Integrating each term over the identical vibrational-state sum
($N_{\max} = 12$), orientation average, halo weight, and mediator form
factor yields the normalized rate decomposition
$R_{\mathrm{CH}}/R_{\mathrm{coh}} + R_{\mathrm{CN}}/R_{\mathrm{coh}} + R_{\mathrm{int}}/R_{\mathrm{coh}} = 1$.

The two-stretch HCN NAC channel exhibits strong destructive interference
across both mediator regimes. For a heavy mediator, the separately
integrated C--H, C--N, and interference contributions relative to the
coherent rate $R_{\mathrm{coh}}$ are $(1.57, 1.29, -1.86)$ at
$m_{\chi} = 99~\mathrm{MeV}$ and $(1.53, 1.48, -2.01)$ at
$m_{\chi} = 200~\mathrm{MeV}$. For a light mediator, destructive
interference remains substantial, yielding $(1.31, 0.67, -0.98)$ at
$99~\mathrm{MeV}$ and $(1.34, 0.73, -1.07)$ at $200~\mathrm{MeV}$ (small
departures of the sums from unity reflect rounding). Because the negative
cross term strongly suppresses $R_{\mathrm{coh}}$, individual squared bond
rates can exceed the total coherent rate. All sensitivity projections below
use the full coherent atomic amplitude.

\begin{figure}[!htbp]
\centering
\includegraphics[width=0.9\linewidth,height=0.68\textheight,keepaspectratio]{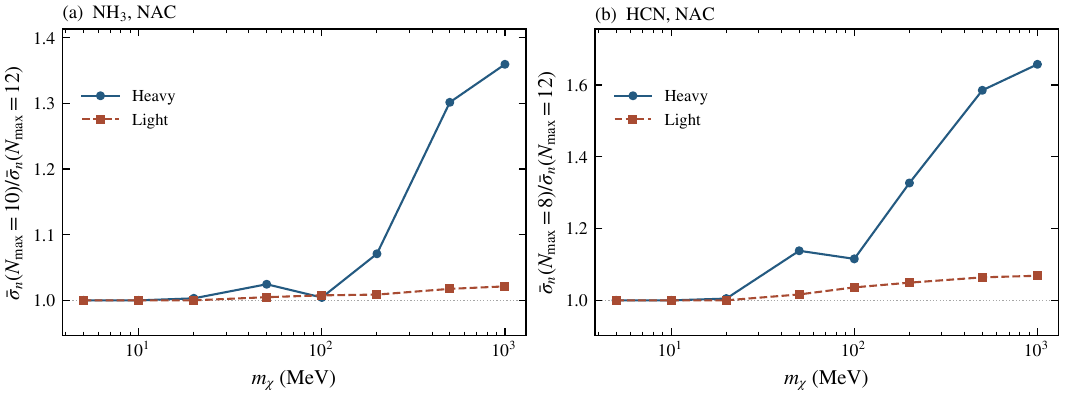}%
\caption{Occupation-cutoff dependence of the NAC projected cross section.
(a)~NH$_3$: $N_{\max} = 10$ relative to $12$, evaluated on a matched
640-point momentum grid and 96-direction orientation grid. (b)~HCN
two-stretch model: $N_{\max} = 8$ relative to $12$, using a matched
2560-point momentum grid and 192-point axial quadrature. Symbols denote
calculated mass points; connecting lines guide the eye. Heavy and light
mediators share identical molecular inputs.}
\label{fig:3}
\end{figure}

Figure~\ref{fig:3} quantifies the vibrational occupation-cutoff dependence
of the NAC cross-section projections on matched momentum and orientation
grids. At fixed exposure and event threshold,
\begin{equation}
\frac{\bar{\sigma}_{n}(N_{\mathrm{low}})}{\bar{\sigma}_{n}(N_{\mathrm{high}})}
= 1 + \frac{R_{\mathrm{added}}}{R(N_{\mathrm{low}})},
\label{eq:cutoff_ratio}
\end{equation}
where $R_{\mathrm{added}}$ is the rate contributed by states with
$N_{\mathrm{low}} < \sum_k v_k \le N_{\mathrm{high}}$, ensuring that
ratios remain $\ge 1$. For six-mode NH$_3$ [Fig.~\ref{fig:3}(a)], extending
the cutoff from $N_{\max} = 10$ ($8008$ states) to $N_{\max} = 12$
($18\,564$ states) increases the heavy-mediator ratio to $\approx 1.36$ at
$m_{\chi} = 1~\mathrm{GeV}$, while the light-mediator ratio stays below
$\approx 1.02$ across the full mass range. Similarly, for two-stretch HCN
[Fig.~\ref{fig:3}(b)], comparing $N_{\max} = 8$ ($45$ states) against
$N_{\max} = 12$ ($91$ states) yields a heavy-mediator ratio reaching
$\approx 1.66$ at $1~\mathrm{GeV}$, compared with $\lesssim 1.07$ for a
light mediator.

This sharp contrast follows directly from the momentum transfers sampled by
each mediator (Sec.~\ref{fixed-amplitude-comparison-and-momentum-selection}):
heavy mediators probe progressively larger $q$ as $m_{\chi}$ grows,
increasing $\lambda_{Ak} \propto q$ in Eq.~\eqref{eq:6} and pushing nuclear
recoil strength into higher vibrational occupations, whereas the
light-mediator factor $(q_{\mathrm{ref}}/q)^{4}$ suppresses large $q$ and
keeps the scattering dominated by low-occupation states. The shallow local
minima visible in the heavy-mediator curves (near $m_{\chi} \approx 105~\mathrm{MeV}$
for NH$_3$ and $90~\mathrm{MeV}$ for HCN under finer mass sampling) persist
under momentum- and orientation-grid refinement and reflect a local decrease
in $R_{\mathrm{added}}/R(N_{\mathrm{low}})$. In each panel, the larger
cutoff defines the numerical reference for the ratio, and the remaining
high-mass cutoff sensitivity is incorporated into the interpretation of the
projected minima in Sec.~\ref{sec:numerical-scope}.

\section{Heavy and light mediator cross section
projections}\label{sec:mediator}

\subsection{Common calculation and numerical
checks}\label{common-calculation-and-numerical-checks}

Our primary results are projected dark-matter--nucleon reference cross
sections for CO, NH$_3$, and HCN. Within each molecular channel, heavy- and
light-mediator projections share the normalization in Eq.~\eqref{eq:9},
isotropic orientation averaging, halo parameters, and fixed reference
momentum $q_{\mathrm{ref}}$, cleanly isolating the mediator form factor.
The vibrational models remain explicit: NH$_3$ retains six harmonic modes
with $N_{\max} = 10$, HCN retains two harmonic stretches with
$N_{\max} = 12$, and CO uses reconstructed spectroscopic Morse
wavefunctions retaining final levels $n = 0,\ldots,10$.

For the diatomic CO benchmark, we adopt the Morse vibrational potentials
and electronic inputs of Blanco \textit{et al.} \cite{Blanco2022} [Eqs.~(34) and
(35) therein], assigning NAC to the $X\,^1\Sigma^+ \to B\,^1\Sigma^+$
transition ($\Delta E = 10.8~\mathrm{eV}$, axial derivative coupling
$1.50~a_0^{-1}$) and CMR to the $X\,^1\Sigma^+ \to A\,^1\Pi$ transition
($\Delta E = 8.10~\mathrm{eV}$, transition dipole $0.620~a_0$). We retain the axial CMR angular factor of Eq.~(18) of Ref.~\cite{Blanco2022} for this CO benchmark. At each momentum and vibrational level we average the full transition probability, including the Morse recoil overlaps, over an isotropic distribution of molecular axes. We then evaluate the heavy- and light-mediator rates over $1$--$1000$~MeV. This procedure gives the total rate for a randomly oriented target. Comparisons involving CO CMR refer specifically to this angular convention.

For the HCN CMR channel, we computed the singlet $A_1 \to B_1$ transition
in Molpro using internally contracted multireference configuration
interaction (MRCI) \cite{Werner1988,Knowles1992,Shamasundar2011} with a state-averaged
CASSCF(10e,9o) reference and the aug-cc-pVQZ basis in $C_{2v}$ symmetry.
This yields a vertical excitation energy of $9.361~\mathrm{eV}$ and a
transverse transition dipole magnitude of $0.4013~a_0$. A single
perpendicular electronic component is represented by the azimuth-averaged
tensor $D^2\operatorname{diag}(1/2,1/2,0)$ with electronic multiplicity
set to unity (including both degenerate components of a $\Pi$ state would
lower the projected CMR cross section by a factor of two). The nuclear
response uses the same two-stretch common-harmonic basis as the HCN NAC
calculation.

To verify the implementation, an independent evaluation of the absolute
rate prefactor reproduces the two-stretch heavy-mediator HCN NAC cross
sections at $5, 10, 20, 50,$ and $100~\mathrm{MeV}$ to within $0.12\%$.
Numerical integration stability was checked via paired refinements of the
momentum and orientation quadratures at fixed molecular basis, quantified
by $\delta_{\mathrm{grid}} = 100\,|\bar{\sigma}_n^{\mathrm{coarse}}/\bar{\sigma}_n^{\mathrm{fine}} - 1|\%$.
Refining NH$_3$ from $640$ momentum points and $96$ orientations to
$1280/192$ produces a maximum shift of $0.38\%$ (heavy-mediator NAC at
$20~\mathrm{MeV}$); refining two-stretch HCN from $2560/192$ to $5120/384$
gives a maximum shift of $1.78\%$ (heavy-mediator CMR at $500~\mathrm{MeV}$).
Paired refinements for CO ($640/96$ vs.\ $960/144$) confirm comparable
stability; full grid specifications are summarized in Appendix~\ref{sec:reproducible-numerical-record}.

\subsection{Heavy mediator results}\label{heavy-mediator-results}

\begin{figure}[!htbp]
\centering
\includegraphics[width=0.9\linewidth,height=0.68\textheight,keepaspectratio]{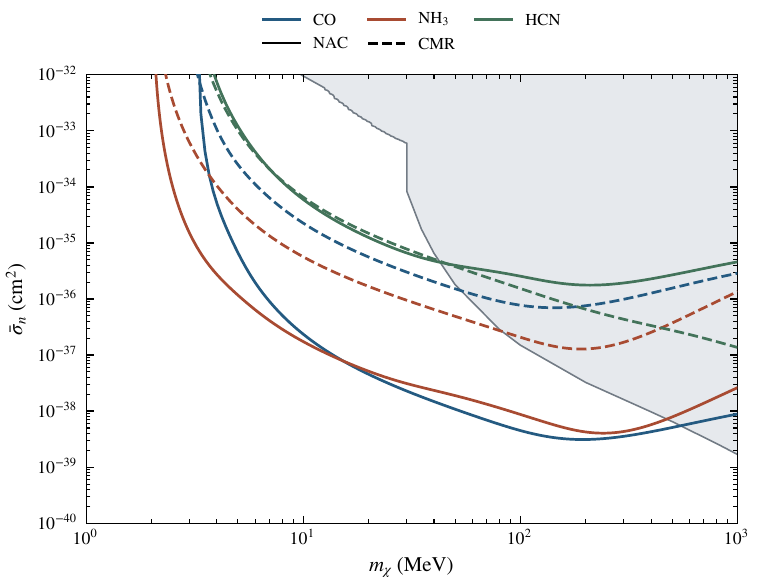}
\caption{Heavy-mediator projected dark-matter--nucleon cross sections for
a $1~\mathrm{kg~yr}$ exposure, unit efficiency, and $N_{\mathrm{sig}} = 3$.
Solid and dashed curves denote NAC and CMR, respectively. CO uses a
finite-level Morse model; NH$_3$ retains six harmonic modes with
$N_{\max} = 10$; HCN retains two stretches with $N_{\max} = 12$. HCN CMR
uses the MRCI $A_1 \to B_1$ channel specified in
Sec.~\ref{common-calculation-and-numerical-checks}. Gray shading indicates the region
above the lowest available Migdal upper limit at each mass among the
selected XENON, SENSEI, and PandaX-4T results
\cite{Essig2020,SENSEI2025,PandaX2023}. The step at $30~\mathrm{MeV}$
marks the lower mass endpoint of the PandaX-4T analysis.
Occupation-cutoff dependence is quantified in
Fig.~\ref{fig:3}.}
\label{fig:4}
\end{figure}

Figure~\ref{fig:4} shows the heavy-mediator cross-section projections for
a $1~\mathrm{kg~yr}$ exposure, unit efficiency, and $N_{\mathrm{sig}} = 3$.
The NAC curves reach sampled minima of $4.05 \times 10^{-39}~\mathrm{cm}^2$
for NH$_3$ near $240~\mathrm{MeV}$ and $1.76 \times 10^{-36}~\mathrm{cm}^2$
for HCN near $210~\mathrm{MeV}$, compared with
$3.12 \times 10^{-39}~\mathrm{cm}^2$ near $190~\mathrm{MeV}$ for the CO
Morse benchmark (Table~\ref{tab:2}). Because of its smaller electronic gap
($6.74~\mathrm{eV}$ vs.\ $10.20~\mathrm{eV}$ for HCN and $10.8~\mathrm{eV}$
for CO), NH$_3$ opens kinematically at lower dark-matter masses
($m_{\chi} \lesssim 3~\mathrm{MeV}$) and achieves nearly three orders of
magnitude stronger NAC reach than HCN---reflecting the combined effects of
the $1/(\Delta E_\alpha^e)^2$ scaling of the squared NAC amplitude, the larger halo velocity
integral $\eta(v_{\min})$, the $E$-state multiplicity of two, larger number of target molecules per kilogram $N_T$, and the destructive bond interference
present in HCN.

In CO and NH$_3$, NAC exceeds CMR sensitivity by $1\text{--}2$ orders of
magnitude across the peak mass region. In HCN, by contrast, the two
mechanisms are comparable near $100~\mathrm{MeV}$, and the two-stretch
HCN CMR curve continues to decrease monotonically up to
$m_{\chi} = 1~\mathrm{GeV}$. This high-mass trend reflects the angular
interplay between the transverse transition dipole and the axial stretching
basis: the rate-weighted median momentum transfer in heavy-mediator HCN CMR
grows from $238~\mathrm{keV}$ at $m_{\chi} = 100~\mathrm{MeV}$ to
$2.10~\mathrm{MeV}$ at $1~\mathrm{GeV}$, because nearly transverse recoils
can carry a large total momentum $q$ while keeping the axial component
$q_z$ small enough that the two-stretch overlaps remain unsuppressed. In a
control calculation where the same dipole is rotated onto the molecular
axis while holding all other inputs fixed, the high-mass CMR curve turns
upward as expected. The matched four-mode calculation increases the heavy-mediator CMR cross section by $59.9\%$ at 200~MeV (Appendix~\ref{sec:updated-four-mode-hcn-comparison}). Above 200~MeV the trend in Fig.~\ref{fig:4} describes the two-stretch model only.

For the experimental comparison in Fig.~\ref{fig:4}, we digitized
the XENON10, XENON100, and XENON1T Migdal limits from the upper panel of
Fig.~3 of Ref.~\cite{Essig2020}, the solid cyan curve in the lower-left
panel of Fig.~2 of Ref.~\cite{SENSEI2025}, and the heavy-mediator
S2-only Migdal limit in the right panel of Fig.~3 of Ref.~\cite{PandaX2023}.
The XENON10 data underlying the xenon reanalysis were reported in
Ref.~\cite{XENON10Angle2011}. We interpolate each curve linearly in
logarithmic mass and cross section within its published range and take
the lowest available upper limit. Each analysis retains its own halo
and statistical assumptions. This comparison does not combine likelihoods.

At $m_\chi=200~\mathrm{MeV}$, for example, the approximate PandaX-4T
upper limit is $3.3\times10^{-38}~\mathrm{cm}^2$. The NH$_3$ NAC
projection lies below this limit at $4.25\times10^{-39}~\mathrm{cm}^2$,
whereas the CMR projection lies above it at
$1.28\times10^{-37}~\mathrm{cm}^2$. Thus, at this mass the projected
gain relative to the selected limits comes from the NAC channel.
The comparison uses the idealized three-event benchmark and does not
account for detector backgrounds or losses.

\subsection{Light mediator results}\label{light-mediator-results}

\begin{figure}[!htbp]
\centering
\includegraphics[width=0.9\linewidth,height=0.68\textheight,keepaspectratio]{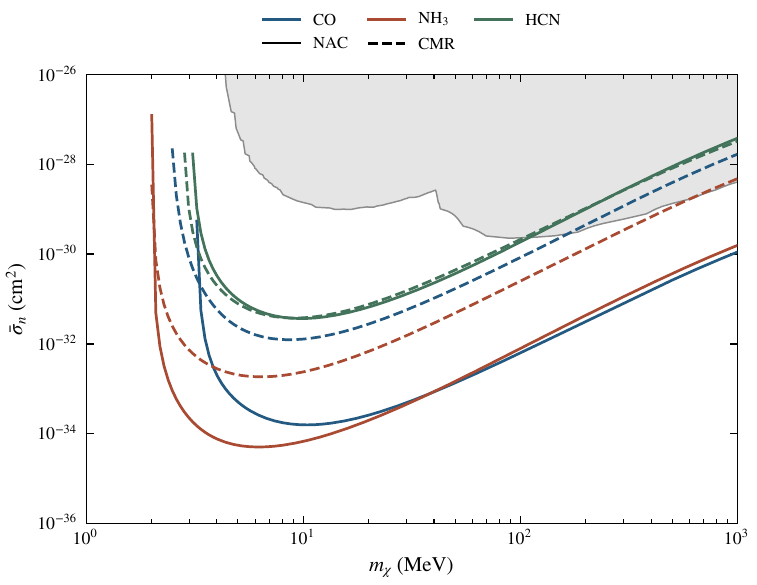}
\caption{Projected dark-matter--nucleon reference cross sections
for CO, NH$_3$, and HCN under a light mediator with
$F_{\mathrm{DM}}(q)=(q_{\mathrm{ref}}/q)^2$ and
$q_{\mathrm{ref}}=\alpha m_e=3.729~\mathrm{keV}$.
The exposure, halo parameters, molecular inputs, and vibrational
bases are identical to those in Fig.~\ref{fig:4}.
Solid and dashed curves denote the NAC and CMR channels,
respectively. The gray shaded region represents the XENON
Migdal exclusion limits~\cite{Essig2020}.}
\label{fig:5}
\end{figure}

Figure~\ref{fig:5} presents the light-mediator projections
for the same molecular channels and vibrational bases as
Fig.~\ref{fig:4}. The light-mediator form factor
$F_{\mathrm{DM}}^{\mathrm{L}}(q)=(q_{\mathrm{ref}}/q)^2$,
with $q_{\mathrm{ref}}=\alpha m_e=3.729~\mathrm{keV}$,
introduces a momentum-dependent weighting factor
$(q_{\mathrm{ref}}/q)^4$ in Eq.~\eqref{eq:9}.

For comparison, the gray shaded region shows the XENON10,
XENON100, and XENON1T Migdal limits from the lower panel
of Fig.~3 of Ref.~\cite{Essig2020}. We retain the local
dark-matter density adopted in that analysis,
$\rho_\chi=0.3~\mathrm{GeV\,cm^{-3}}$, while our molecular
projections use $\rho_\chi=0.4~\mathrm{GeV\,cm^{-3}}$.

Switching to a light mediator shifts all NAC sensitivity minima sharply
toward lower dark-matter masses (Table~\ref{tab:2}): from
$\sim 190\text{--}240~\mathrm{MeV}$ down to $6.2~\mathrm{MeV}$ for NH$_3$
($5.01 \times 10^{-35}~\mathrm{cm}^2$), $10.0~\mathrm{MeV}$ for HCN
($3.67 \times 10^{-32}~\mathrm{cm}^2$), and $10.4~\mathrm{MeV}$ for CO
($1.56 \times 10^{-34}~\mathrm{cm}^2$).

At fixed derivative coupling, increasing the NH$_3$ NAC gap to the
8.195~eV vertical energy reported for the lowest $^1E$ state in
Ref.~\cite{LimaoVieira2019} shifts the sampled light-mediator minimum
to 7.38~MeV and raises it to $1.37\times10^{-34}~\mathrm{cm}^2$
(Fig.~\ref{fig:nh3-gap}). The NH$_3$ projection reaches smaller cross
sections than CO at low mass for both gaps, but their crossing moves
from 36.82--38.45~MeV for the reference gap to 10.00--10.44~MeV for
the higher gap on the common mass grid. The position of the NH$_3$ minimum thus depends on the assumed
electronic gap. At either gap, however, peak sensitivity occurs at a
much lower mass for a light mediator than for a heavy mediator.

\begin{table}[!htbp]
\centering\small
\caption{Lowest sampled NAC reference-cross-section projections and
corresponding dark-matter masses for the specified molecular channels and
vibrational cutoffs. The NH$_3$ entries use the 6.7428~eV NAC gap.
Occupation-cutoff dependence is quantified in
Fig.~\ref{fig:3}.}
\label{tab:2}
\begin{tabular}{lcccc}
\hline
Molecule & Heavy $\bar{\sigma}_n$ ($\mathrm{cm}^2$) & Mass (MeV) & Light $\bar{\sigma}_n$ ($\mathrm{cm}^2$) & Mass (MeV) \\
\hline
CO     & $3.12 \times 10^{-39}$ & 191.9 & $1.56 \times 10^{-34}$ & 10.4 \\
NH$_3$ & $4.05 \times 10^{-39}$ & 238.4 & $5.01 \times 10^{-35}$ &  6.2 \\
HCN    & $1.76 \times 10^{-36}$ & 209.3 & $3.67 \times 10^{-32}$ & 10.0 \\
\hline
\end{tabular}
\end{table}

\subsection{Momentum transfer and mediator dependence in HCN}
\label{fixed-amplitude-comparison-and-momentum-selection}

To understand why all three molecules in Table~\ref{tab:2} reach peak
sensitivity at lower masses for a light mediator, we examine the HCN
NAC channel. Its projected cross section reaches a minimum on our
mass grid at $209.3~\mathrm{MeV}$ for a heavy mediator and
$10.0~\mathrm{MeV}$ for a light mediator.
At each dark-matter mass, we vary only the mediator form factor,
keeping the molecular amplitudes, two-stretch basis
($N_{\max}=12$), halo model, and exposure fixed.

\begin{figure}[!htbp]
\centering
\includegraphics[width=0.48\linewidth,height=0.68\textheight,keepaspectratio]{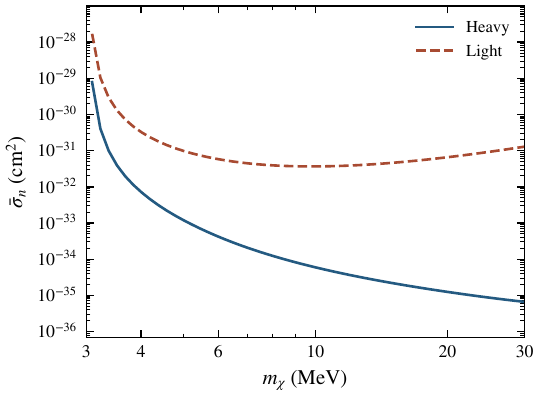}
\caption{Projected dark-matter--nucleon reference cross sections
for the HCN two-stretch NAC channel ($N_{\max}=12$) for heavy and
light mediators. Both projections assume three expected events in
$1~\mathrm{kg\,yr}$ at unit efficiency.}
\label{fig:6}
\end{figure}

Figure~\ref{fig:6} shows how the projections separate near the
light-mediator minimum. Between $10$ and $30~\mathrm{MeV}$, the
light-mediator curve turns upward while the heavy-mediator curve
continues to fall. For a fixed expected event count, Eq.~\eqref{eq:9}
gives $\bar{\sigma}_n^{\mathrm L}/\bar{\sigma}_n^{\mathrm H}
=R_{\mathrm H}/R_{\mathrm L}$. The ratio increases from
approximately $82$ at $5~\mathrm{MeV}$ to $617$ at $10~\mathrm{MeV}$
and $5283$ at $20~\mathrm{MeV}$.

For fixed molecular inputs and dark-matter mass,
the differential rate kernels obtained from
Eq.~\eqref{eq:9} satisfy
\begin{equation}
\frac{dR_{\mathrm L}}{d\ln q}
=\left(\frac{q_{\mathrm{ref}}}{q}\right)^4
\frac{dR_{\mathrm H}}{d\ln q}.
\label{eq:mediator-weight}
\end{equation}
As shown in Eq.~\eqref{eq:mediator-weight},
the light-mediator interaction preferentially weights
smaller momentum transfers.
As $m_\chi$ increases, larger momentum transfers become accessible, but the
$q^{-4}$ weighting suppresses their contribution to $R_{\mathrm L}$.
Between $10$ and $30~\mathrm{MeV}$, $R_{\mathrm L}$ grows more slowly
than $m_\chi\mu_{\chi n}^2$ and $R_{\mathrm H}$ grows faster, accounting
for the opposite slopes in Fig.~\ref{fig:6}.

\begin{figure}[!htbp]
\centering
\includegraphics[width=0.9\linewidth,height=0.68\textheight,keepaspectratio]{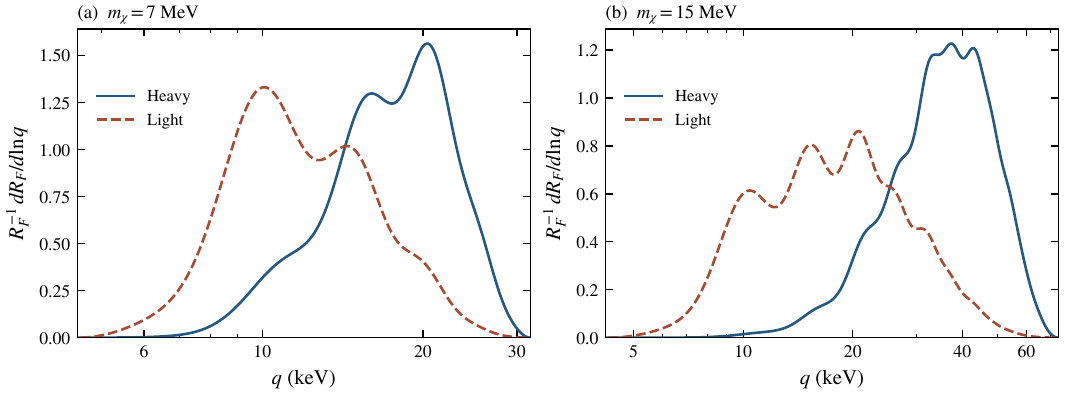}
\caption{Normalized HCN NAC momentum-transfer distributions
$R_F^{-1}\,dR_F/d\ln q$ (unit integral over $d\ln q$) for the two-stretch
model at (a)~$m_\chi = 7~\mathrm{MeV}$ and (b)~$m_\chi = 15~\mathrm{MeV}$.
Solid and dashed curves denote heavy and light mediators, respectively,
isolating the momentum-distribution shape from the absolute event-rate
scale.}
\label{fig:7}
\end{figure}

Figure~\ref{fig:7} shows which momenta dominate on either side of the
$10~\mathrm{MeV}$ minimum. We normalize each spectrum to unit area
in $\ln q$ to compare its shape independently of the total rate.
At $m_\chi=7~\mathrm{MeV}$ [Fig.~\ref{fig:7}(a)], the heavy- and
light-mediator spectra peak near $20$ and $10~\mathrm{keV}$,
respectively. At $15~\mathrm{MeV}$ [Fig.~\ref{fig:7}(b)],
both peaks shift to larger $q$, and the light-mediator peak remains
at lower momentum than the heavy-mediator peak.

This preference for lower $q$ also helps explain the weaker cutoff
dependence of the light-mediator projections in Fig.~\ref{fig:3}.
For a fixed recoil direction, the vibrational recoil parameter
$\lambda_{Ak}$ in Eq.~\eqref{eq:6} scales with $q$. Suppressing large
momentum transfers therefore reduces the contribution of highly
excited vibrational states. The residual cutoff dependence at higher
masses is one of the limitations we examine next.
\section{Discussion and model scope}\label{sec:numerical-scope}

Our projections combine coherent, state-resolved polyatomic amplitudes with
an explicit exposure normalization. Their physical interpretation is
governed by four modeling choices: vibrational occupation support and
harmonicity, transverse bending coordinates in linear HCN, electronic
channel selection, and molecular translational kinematics.

First, the occupation tests in Fig.~\ref{fig:3} demonstrate that higher
vibrational levels increasingly affect heavy-mediator projections at
$m_{\chi} \gtrsim 100~\mathrm{MeV}$, whereas the light-mediator minima near
$6\text{--}10~\mathrm{MeV}$ remain well converged within the truncated
harmonic bases. Table~\ref{tab:2} therefore reports minima defined within
the stated bases. On the matched 640-point momentum grid with 96 orientations, increasing the NH$_3$ cutoff from 10 to 12 lowers the sampled heavy-mediator NAC minimum from $4.05\times10^{-39}$ to $3.56\times10^{-39}~\mathrm{cm}^2$ and shifts its mass from 238 to 260~MeV. Appendix~\ref{sec:reproducible-numerical-record} also quantifies the weight of vibrationally energetic final states. Near the heavy-mediator minima these states contribute appreciably, so the leading-order NAC approximation introduces a further model dependence. More broadly, real polyatomic molecules undergo
significant excited-state geometry relaxation (such as planarization of
NH$_3$ in low-lying Rydberg states and bending of HCN in valence excited
states) and possess chemical bond-dissociation thresholds below the
$6\text{--}10~\mathrm{eV}$ electronic gaps considered here. Extending the
present vertical-excitation benchmark to highly excited, anharmonic, or
dissociative regimes requires explicit excited-state potential-energy
surfaces \cite{Essig2019}.

Second, Appendix~\ref{sec:updated-four-mode-hcn-comparison}
and Fig.~\ref{fig:S1} examine the effect of adding
the degenerate HCN bending pair at
$741.16~\mathrm{cm^{-1}}$
(using reconstructed transverse displacement vectors) while holding the
reference geometry, electronic gap, bond derivatives, and stretching
vectors fixed. Although the axial electronic derivative coupling has zero
projection onto the bending directions, bending modes still enter the
nuclear recoil overlaps $F_{A,\mathbf{v}}(\mathbf{q})$. At $m_{\chi} = 5$
and $10~\mathrm{MeV}$, the four-mode and two-stretch NAC projections agree
to within $2\%$ for both mediators. At higher masses, however, the
four-mode cross sections increase relative to the two-stretch model by
$61.6\%$ ($8.8\%$) at $50~\mathrm{MeV}$ and $31.3\%$ ($17.2\%$) at
$200~\mathrm{MeV}$ for a heavy (light) mediator. Two effects contribute to
this increase: physically, adding bending modes introduces extra
Debye--Waller factors $e^{-\lambda_{Ak}^2/2}$ whose strength is recovered
only by populating higher-energy bending excitations; numerically,
imposing a shared total occupation cap ($v_1 + v_2 + v_3 + v_4 \le 12$)
reduces the occupation budget available to the stretches at large $q$.
Direct Hessian bending vectors and independent stretch/bend cutoff studies
are therefore natural next steps for full four-mode HCN convergence.

Third, the selected electronic transitions define the scope of target and
mechanism comparisons. HCN CMR and NAC involve different electronic
excitations and are evaluated separately, just as the NH$_3$ CMR
($3s\,^1A_1$) and NAC ($E$-pair) curves represent distinct channels.
Figures~\ref{fig:4} and \ref{fig:5} therefore compare the specified electronic channels and multiplicities. For NH$_3$, the factor of two estimates the summed response of the two $E$ components from one calculated derivative coupling. The gap scan in Fig.~\ref{fig:nh3-gap} isolates the energy dependence at fixed coupling. A consistent higher-level prediction would require the derivative coupling at the same electronic-structure level as the gap.

Finally, our baseline calculations adopt the reference kinematics of
Eq.~\eqref{eq:3}. To evaluate center-of-mass translational recoil for a
freely moving gas-phase molecule, we replaced $m_{\chi}$ by the
dark-matter--molecule reduced mass $\mu_{\chi T}$, giving
$v_{\min}^{\mathrm{free}} = v_{\min}^{\mathrm{ref}} + q/(2M_T)$. Across
eight sampled masses from $5$ to $1000~\mathrm{MeV}$ and all tested
NH$_3$ and HCN channels, the largest cross-section increase is $12.75\%$,
occurring for heavy-mediator HCN CMR at $m_{\chi} = 1~\mathrm{GeV}$
($1.37 \times 10^{-37}$ to $1.54 \times 10^{-37}~\mathrm{cm}^2$) where the
sampled momentum transfer is largest. Translating these idealized
gas-phase projections into a realistic experimental reach will require
incorporating medium-dependent translational and rotational dynamics together
with concrete readout channels---such as VUV/optical fluorescence,
molecular dissociation products, or secondary ionization---folded with
detector thresholds, efficiencies, and backgrounds, alongside laboratory
calibration studies using neutron scattering \cite{Kahn2024,Yi2026}.

\section{Conclusions}\label{sec:conclusions}

We have developed a state-resolved framework for polyatomic molecular
Migdal scattering under heavy- and light-mediator dark-matter interactions,
combining \textit{ab initio} electronic transition inputs, coherent atomic
recoil amplitudes, and vibrational-state-dependent kinematics for NH$_3$
and HCN alongside a diatomic CO Morse benchmark.

Our calculations reveal distinct multimode physics that does not appear in
isolated atoms or diatomic molecules. In six-mode NH$_3$, symmetry
selection rules localize $99.97\%$ of the squared projected nonadiabatic
coupling into the two $E$-symmetry mode pairs near $1669$ and
$3646~\mathrm{cm^{-1}}$, yet all six modes remain active in the nuclear
recoil overlaps and final-state sum. In linear HCN, state-averaged CASSCF
derivative couplings show that the C--H and C--N bond amplitudes interfere
destructively in the coherent NAC rate across both mediator regimes,
suppressing the total rate substantially below the incoherent sum of
individual bond contributions.

For a $1~\mathrm{kg~yr}$ exposure, unit efficiency, and a three-event
criterion, heavy-mediator NAC projections reach sampled minima of
$4.05 \times 10^{-39}~\mathrm{cm}^2$ for NH$_3$ ($m_{\chi} \approx 240~\mathrm{MeV}$)
and $1.76 \times 10^{-36}~\mathrm{cm}^2$ for HCN ($m_{\chi} \approx 210~\mathrm{MeV}$),
compared with $3.12 \times 10^{-39}~\mathrm{cm}^2$ for CO
($m_{\chi} \approx 190~\mathrm{MeV}$). Applying the light-mediator form
factor $F_{\mathrm{DM}} = (q_{\mathrm{ref}}/q)^2$ to the identical
molecular amplitudes shifts the differential response to smaller momentum
transfers, moves the NAC minima to $5.01 \times 10^{-35}~\mathrm{cm}^2$
near $6.2~\mathrm{MeV}$ for NH$_3$ at its reference gap, $3.67 \times 10^{-32}~\mathrm{cm}^2$
near $10.0~\mathrm{MeV}$ for HCN, and $1.56 \times 10^{-34}~\mathrm{cm}^2$
near $10.4~\mathrm{MeV}$ for CO, and strongly suppresses sensitivity to
vibrational occupation truncation.

Systematic tests of occupation cutoffs, transverse bending coordinates in
HCN, integration grids, and free-molecule recoil kinematics quantify the sensitivity of the predictions to these modeling choices across the sub-GeV mass range. The
framework established here provides a controlled foundation for future
extensions incorporating excited-state geometry relaxation, anharmonic and
dissociative potential-energy surfaces, non-perturbative vibronic
couplings, and detector-specific readout modeling.

\section*{Acknowledgements}
This work is supported by the National Natural Science Foundation of the People's Republic of China (No. 12563001), and the Natural Science Foundation of Xinjiang Uygur Autonomous Region of China (No. 2025D01C48).

\newpage
\appendix

\section{Effect of bending modes on the HCN cross-section projections}
\label{sec:updated-four-mode-hcn-comparison}

The primary HCN projections retain the two stretching modes.
To assess the effect of the omitted bending degrees of freedom,
we compare this reference model with a four-mode harmonic extension.
The latter includes a degenerate bending pair at
741.16~cm$^{-1}$ and the two stretching modes at
2215.36 and 3601.22~cm$^{-1}$.
The stretching displacement vectors are retained from the reference
model, whereas the transverse bending vectors are reconstructed
subject to the translational and rotational constraints of a
linear molecule.

The comparison uses the same reference geometry, electronic excitation
energy, and Cartesian nonadiabatic derivative couplings.
Both calculations employ 640 momentum points and 192 molecular
orientations, with a total vibrational occupation cutoff of
$N_{\max}=12$.
The retained final states satisfy
\begin{align}
    v_3+v_4 &\leq 12
    &&\text{(two-stretch model)},\\
    v_1+v_2+v_3+v_4 &\leq 12
    &&\text{(four-mode model)},
\end{align}
where $v_1$ and $v_2$ label the bending occupations, and
$v_3$ and $v_4$ label the stretching occupations.
The same total occupation cutoff therefore defines different
final-state spaces in the two models.

To quantify the difference, we define the relative change
in the projected reference cross section as
\begin{equation}
    \Delta_{\sigma}^{X}(m_\chi)
    =
    \frac{
        \bar{\sigma}_{n,\mathrm{4m}}^{X}(m_\chi)
    }{
        \bar{\sigma}_{n,\mathrm{2s}}^{X}(m_\chi)
    }
    -1,
    \qquad X=\mathrm{H},\mathrm{L},
    \label{eq:hcn_bending_difference}
\end{equation}
where $\mathrm{4m}$ and $\mathrm{2s}$ denote the four-mode
and two-stretch calculations, respectively, and
$\mathrm{H}$ and $\mathrm{L}$ denote heavy and light mediators.
A positive value indicates a larger projected cross section
in the four-mode model.

Figure~\ref{fig:S1} compares the resulting NAC cross-section
projections.
At $m_\chi=5$ and $10$~MeV, the four-mode cross sections differ
from the two-stretch results by less than approximately $2\%$
for both mediators.
The differences become larger at higher masses.
At $50$~MeV, the four-mode cross sections are approximately
$61.6\%$ and $8.8\%$ higher for heavy and light mediators,
respectively.
At $200$~MeV, the corresponding increases are approximately
$31.3\%$ and $17.2\%$.
These changes quantify a mass-dependent bending-mode effect that is visually compressed on logarithmic cross-section axes.

For the HCN CMR channel, the same matched calculation gives heavy-mediator cross sections of $6.56\times10^{-37}$ and $1.05\times10^{-36}~\mathrm{cm}^2$ at 200~MeV in the two-stretch and four-mode bases, respectively. Using the unrounded rates, the increase is $59.9\%$ for the heavy mediator and $2.5\%$ for the light mediator. The matched scan ends at 200~MeV.
 
Although the electronic derivative-coupling projections onto
the bending directions vanish in the adopted reference model,
the bending modes still enter the nuclear recoil overlaps
and the vibrational final-state sum.
Their contribution is evaluated through the complete retained nuclear response.

The comparison quantifies the response to adding reconstructed bending coordinates at a common total occupation cutoff. The small changes at the low-mass representative points and the larger changes at higher masses establish a mass-dependent sensitivity to bending-coordinate treatment. The primary curves use the two-stretch basis, while Fig.~\ref{fig:S1} documents this additional model dependence. Independent Hessian validation, occupation-cutoff refinement, and anharmonic calculations extend this comparison beyond the present reconstructed harmonic basis.

\setcounter{figure}{0}
\renewcommand{\thefigure}{S\arabic{figure}}
\renewcommand{\figurename}{FIG.}
\renewcommand{\theHfigure}{S\arabic{figure}}

\begin{figure}[!htbp]
    \centering
    \includegraphics[
        width=0.9\linewidth,
        height=0.68\textheight,
        keepaspectratio
    ]{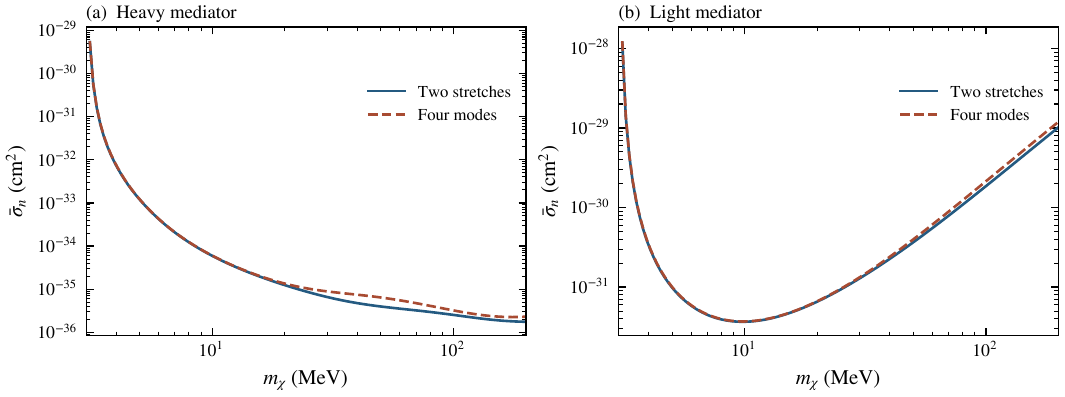}
    \caption{
        Comparison of HCN NAC reference-cross-section projections
        obtained with the two-stretch model and a four-mode
        harmonic extension.
        Both calculations use $N_{\max}=12$, 640 momentum points,
        and 192 molecular orientations.
        The four-mode model includes a degenerate bending pair
        at 741.16~cm$^{-1}$ with reconstructed transverse
        displacement vectors and retains the same stretching modes,
        electronic excitation energy, and Cartesian derivative
        couplings as the two-stretch model.
        (a) Heavy mediator.
        (b) Light mediator.
        The comparison uses a reconstructed harmonic bending basis at the stated finite cutoff.
    }
    \label{fig:S1}
\end{figure}

\section{Reproducible numerical record}
\label{sec:reproducible-numerical-record}

The primary plots use 1280 momentum points and 192 orientations
for NH$_3$, 5120 momentum points and 384 axial quadrature points
for two-stretch HCN, and 640 momentum points and 96 axial
quadrature points for CO.

The supplementary two-stretch versus four-mode HCN comparison
uses matched grids of 640 momentum points and 192 orientations
over a mass scan extending to 200~MeV.
Both models use $N_{\max}=12$ in this comparison.
The main harmonic cutoffs are $N_{\max}=10$ for NH$_3$
and $N_{\max}=12$ for HCN; the CO reconstruction retains
$n\leq10$.
Coarser-grid and larger-basis variants are stored separately
rather than overwritten.

\paragraph{Vibrational energy in the NAC rate.}
For each mass and mediator we sum the contributions to Eq.~\eqref{eq:9} from states with $\sum_k v_k\hbar\omega_k>0.2\Delta E^e_\alpha$ and divide by the full NAC rate at the same cutoff. We choose 0.2 to characterize the sampled vibrational energies. At the sampled light-mediator minima the fractions are $0.0011\%$ for NH$_3$ (6.20~MeV) and $0.0050\%$ for HCN (10.0~MeV). At the heavy-mediator minima they reach $43.5\%$ for NH$_3$ (238.4~MeV) and $36.1\%$ for HCN (209.3~MeV), increasing to $66.8\%$ and $50.9\%$ at 1~GeV. These fractions describe the weight of final states within the leading-order calculation. Quantifying the error of Eq.~\eqref{eq:7} would require a calculation beyond that approximation.

\begin{figure}[!htbp]
  \centering
  \includegraphics[width=0.96\linewidth]{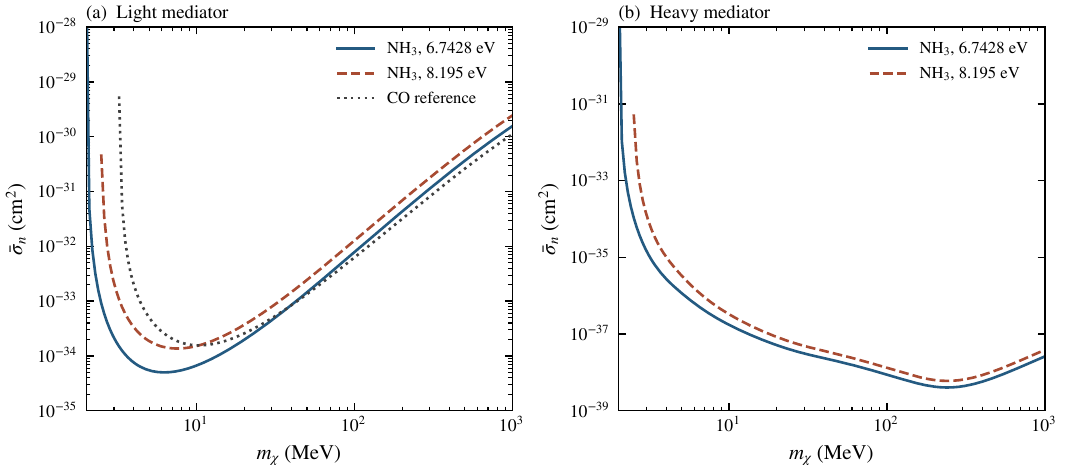}
 \caption{NH$_3$ NAC reference-cross-section projections
for electronic gaps of 6.7428 and 8.195~eV
at fixed derivative coupling.
(a) Light mediator, with the CO NAC reference
shown for comparison.
(b) Heavy mediator.
Both panels use the exposure and halo assumptions
of the main calculation.}
  \label{fig:nh3-gap}
\end{figure}

\paragraph{NH$_3$ excitation-gap dependence.}
We vary the electronic gap from 6.7428 to 8.195~eV in both the NAC
amplitude [Eq.~\eqref{eq:7}] and the state-resolved excitation energy
[Eq.~\eqref{eq:2}] that determines the minimum speed and momentum
bounds. Both scans use the same derivative coupling, six vibrational
modes, $N_{\max}=10$, 1280 momentum points, and 192 orientations.
The light-mediator minimum increases by a factor of 2.73. For a heavy
mediator the minimum rises from $4.05\times10^{-39}$ to
$6.02\times10^{-39}~\mathrm{cm}^2$ at the same sampled mass of
238.43~MeV (Fig.~\ref{fig:nh3-gap}).

\clearpage
\Urlmuskip=0mu plus 1mu\relax
\bibliographystyle{apsrev4-1}
\bibliography{ref}

\end{document}